%% file: main.tex
\documentclass[lettersize,journal]{IEEEtran}
\usepackage{amsmath,amsfonts}
\usepackage{algcompatible}
\usepackage{algorithm}
\usepackage{array}
\usepackage[caption=false,font=normalsize,labelfont=sf,textfont=sf]{subfig}
\usepackage{textcomp}
\usepackage{stfloats}
\usepackage{url}
\usepackage{verbatim}
\usepackage{graphicx}
\usepackage{multirow}
\usepackage[table]{xcolor}
\usepackage{cite}
\usepackage{pifont}
\usepackage{amssymb}
\usepackage{algpseudocode}
\usepackage{booktabs}
\usepackage{pifont}
\newcommand{\cmark}{\ding{51}}
\newcommand{\xmark}{\ding{55}}
\begin{document}

\title{Learning to Inherit: Distillation-Resilient Watermarking for Text-to-Image Diffusion Models}

\author{
Yaopeng Wang, Huiyu Xu, Zhibo Wang,~\IEEEmembership{Senior Member,~IEEE}, Xiujin Liu, Zhichao Li, Jiacheng Du, \\Qiu Wang, and Kui Ren,~\IEEEmembership{Fellow,~IEEE}

\thanks{Yaopeng Wang is with the School of Cyber Science and Engineering, Southeast University, Nanjing 211189, China, and also with the State Key Laboratory of Blockchain and Data Security, Zhejiang University, Hangzhou 310027, China(e-mail: yaopengwang@seu.edu.cn).

Huiyu Xu, Zhibo Wang, Zhichao Li, Jiacheng Du, and Qiu Wang are with the State Key Laboratory of Blockchain and Data Security, Zhejiang University, Hangzhou 310027, China, and also with the Hangzhou High-Tech Zone (Binjiang) Institute of Blockchain and Data Security, Hangzhou, Zhejiang 310012, China (e-mail: \{huiyuxu, zhibowang, mugen, jcdu, wang2qiu\}@zju.edu.cn).

Xiujin Liu is with the University of Michigan, Ann Arbor, MI, USA. (e-mail: jeanliu@umich.edu).

Kui Ren is with the State Key Laboratory of Blockchain and Data Security, Zhejiang University, Hangzhou 310027, China, and also with the School of Cyber Science and Engineering, Southeast University, Nanjing 211189, China (e-mail: kuiren@zju.edu.cn).}
\thanks{
Yaopeng Wang and Huiyu Xu are co-first authors.

Corresponding author: Kui Ren.
}
}



\maketitle

\input{0_abs}


\input{1_intro}

\input{2_related}
\input{3_method}
\input{4_exp}

\input{6_conclusion}




%
\bibliographystyle{IEEEtran}
\bibliography{sample-base}

\end{document}

%% file: 0_abs.tex
\begin{abstract}
Text-to-image (T2I) diffusion models are increasingly accelerated through knowledge distillation, which transfers the generative capability of a multi-step teacher model to an efficient student with substantially fewer sampling steps. 
However, this capability transfer also enables adversaries to derive unauthorized models from protected checkpoints, posing a growing intellectual property risk. While model watermarking provides a practical means of tracing such unauthorized derivatives, existing approaches typically encode ownership evidence as trigger-dependent behaviors or signals attached to individual generations.
Such ownership evidence can be substantially weakened after diffusion distillation because these designs do not explicitly account for which watermark properties are preserved during teacher--student transfer. We analyze diffusion distillation from a distributional perspective and identify that watermark properties consistently manifested in the teacher's regular generation behavior repeatedly participate in teacher--student alignment and are therefore more likely to be inherited by the student. Based on this insight, we propose Hereditary Distributional Watermarking (HDW), which embeds a weak frequency-domain statistical property into regular generation for inheritance and amplifies the same property under a private trigger for ownership verification. HDW further aggregates the inherited statistical evidence across multiple generations to enable reliable verification despite post-distillation signal attenuation and sampling variability.
Extensive experiments across representative diffusion distillation methods demonstrate that HDW enables reliable post-distillation ownership verification, achieving AUCs of 0.95 and 0.94 on DMD2 and PD, respectively, while preserving generation quality and remaining robust to common image perturbations.
\end{abstract}


%% file: 1_intro.tex
\section{Introduction}
Text-to-image (T2I) diffusion models have become a key foundation for modern visual generation, supporting applications such as content creation, advertising, game development, and industrial design~\cite{ho2020denoising,rombach2022high, podell2023sdxl, li2023planning}. However, their iterative denoising process incurs substantial inference latency and computational cost. A growing body of work has therefore explored distillation, consistency learning, and flow-based formulations to reduce the number of sampling steps required by diffusion models~\cite{salimans2022progressive,song2023consistency, luo2023latent,liu2023instaflow,yin2024one,yin2024improved}. By training a student model to reproduce the teacher’s generative behavior, diffusion distillation compresses the teacher’s multi-step generation process into substantially fewer sampling steps while preserving most of its generative capability.

Although existing distillation methods differ in their knowledge-transfer mechanisms~\cite{salimans2022progressive, song2023consistency,yin2024one,yin2024improved}, they share a common objective: reproducing the teacher’s principal generation behavior over the prompts used for distillation. This capability transfer also creates a serious intellectual property risk, particularly because many T2I diffusion models are distributed as downloadable checkpoints or openly released weights to support downstream research and deployment~\cite{wang2023did, peng2025intellectual, qi2026cert, chen2025plugmark, liu2020privacy}. An adversary may use a protected T2I model as the teacher to derive an efficient student that retains much of its generation quality and semantic knowledge~\cite{jagielski2020high}. The resulting student can differ substantially in parameters and sampling procedure, yet still exploit the teacher’s capabilities for unauthorized deployment.

Model watermarking provides a promising means of tracing unauthorized derivatives by embedding owner-specific evidence into a protected model and subsequently verifying its presence in a suspect model~\cite{fernandez2023stable,zhao2023recipe, kim2024wouaf,feng2024aqualora,wang2025sleepermark, darvish2019deepsigns, kirchenbauer2023watermark}. Existing methods typically encode such evidence as trigger-activated generation behaviors~\cite{ma2024safe,wang2025sleepermark} or detectable signals embedded in generated images~\cite{fernandez2023stable,wen2023tree, yang2024gaussian,meng2025latent}. Knowledge distillation, however, does not directly copy every parameter or auxiliary behavior encoded in the teacher. Instead, it optimizes the student to reproduce the teacher’s generation distribution over the prompts and samples used for distillation. Consequently, properties that are consistently manifested in the teacher outputs repeatedly participate in teacher--student alignment and are therefore more likely to be reproduced by the student.

For watermarking, this means that ownership evidence is more likely to survive distillation when the underlying watermark property is consistently expressed in the teacher's regular generation behavior.
However, achieving reliable inheritance while preserving generation fidelity is non-trivial. A watermark that is strongly expressed under regular prompts may be more easily inherited, but can also introduce persistent deviations from the original generation behavior. We therefore seek a design in which a weak statistical property is consistently expressed under regular prompts for inheritance, while the same property is selectively amplified under a private trigger for reliable ownership verification~\cite{kirchenbauer2024reliability}.

Realizing this idea involves three challenges. First, the watermark must be sufficiently present in regular generation to support inheritance, while remaining weak enough to preserve generation fidelity.
Second, the weak statistical bias under regular prompts must be effectively coupled with the stronger trigger-induced verification signal. In particular, both should reflect the same underlying watermark property at different strengths.
Third, the inherited watermark response is attenuated after distillation and varies across generated samples, making reliable verification from a single image difficult.

\begin{figure}[t]
    \centering
    \includegraphics[width=\columnwidth]{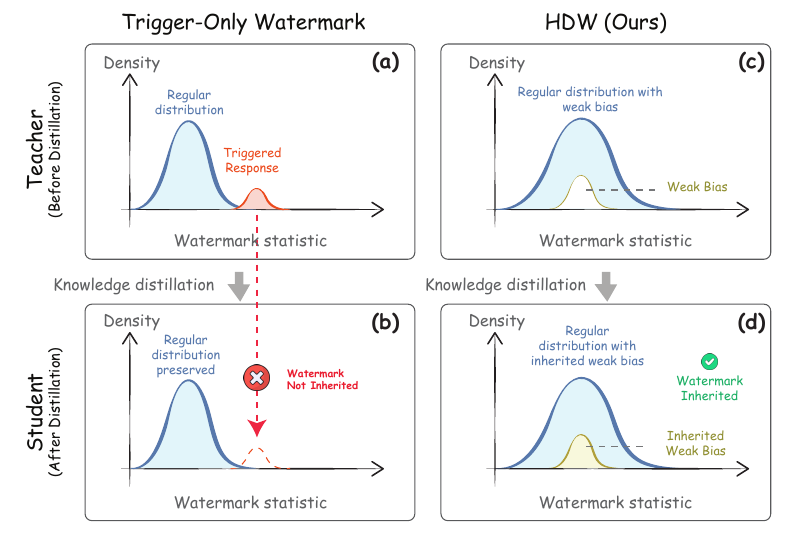}
    \caption{Distributional behavior of watermark inheritance under diffusion distillation.
    HDW introduces a weak watermark bias into regular generation so that the underlying property can participate in distillation and be inherited by the student.}
    \label{fig:motivation}
\end{figure}

To address these challenges, we propose Hereditary Distributional Watermarking (HDW), a distillation-resilient watermarking framework for T2I diffusion models. Fig.~\ref{fig:motivation} illustrates its key intuition using a trigger-only watermark as a representative case. When a watermark property is activated only by a private trigger and remains absent from regular generation, the corresponding trigger-dependent response is unlikely to participate in teacher--student alignment and can be substantially weakened after distillation. HDW instead introduces a weak statistical bias into the watermark statistic under regular generation, allowing the underlying watermark property to participate in the behavior learned during distillation and remain observable in the distilled student.
To instantiate such a distributional property, we employ normalized spectral energy over a private frequency region. Frequency-domain representations provide a structured basis for watermark construction and have been shown to support robustness to common image transformations~\cite{wen2023tree}. More importantly for our setting, the resulting normalized statistic does not depend on a fixed spatial pattern and can be consistently measured across diverse generations and continuously controlled to establish different statistical levels. Under regular prompts, HDW maintains a weak spectral bias while aligning the watermarked model with the original model to preserve generation fidelity. Under the private trigger, the same spectral property is amplified to provide a more distinguishable signal for ownership verification. Since the inherited spectral bias can be attenuated after distillation and vary across individual generations, HDW further aggregates spectral evidence over multiple samples and performs statistical hypothesis testing for reliable black-box verification.

In summary, this work makes the following contributions:

\begin{itemize}
\item We analyze diffusion distillation from a distributional perspective and identify a key principle for watermark inheritance: ownership information should be embedded into the teacher’s regular generation distribution so that it can participate in the behavior learned by the student.
\item We propose Hereditary Distributional Watermarking (HDW), a distillation-resilient watermarking framework that weakly embeds a frequency-domain statistical property for inheritance and amplifies it under a private trigger for verification.
\item Extensive experiments demonstrate that HDW reliably preserves ownership verification capability after diffusion distillation, achieving AUCs of 0.95 and 0.94 on DMD2 and PD, respectively, while maintaining generation quality and robustness.
\end{itemize}

%% file: 2_related.tex
\section{Related Work}

\subsection{Distillation Methods for Diffusion Models}

Diffusion models typically require iterative denoising to generate high-quality images, resulting in substantial inference latency and computational cost. Diffusion distillation addresses this limitation by transferring the generation capability of a multi-step teacher to a more efficient student with substantially fewer sampling steps~\cite{salimans2022progressive,meng2023distillation,liu2025scott,nguyen2024swiftbrush,yin2024improved}.

Existing diffusion distillation methods broadly follow two strategies. One line of work relies on process-level supervision, including intermediate denoising predictions, generation trajectories, or related consistency objectives~\cite{salimans2022progressive, song2023consistency,feng2024relational,liu2025scott, zhou2024simple,ma2025diffusion}.
These methods accelerate generation by encouraging the student to approximate the teacher's denoising behavior across different noise levels. Another line of work performs more direct distributional alignment, optimizing the student to reproduce the teacher's conditional generation distribution without explicitly matching every intermediate denoising step~\cite{yin2024one,yin2024improved, nguyen2024swiftbrush,xie2024distillation}. These two directions represent different mechanisms for transferring generative behavior from teacher to student. We therefore evaluate watermark inheritance under two representative diffusion distillation methods: Progressive Distillation (PD) ~\cite{salimans2022progressive, meng2023distillation} and DMD2 ~\cite{yin2024improved}.

\subsection{Model Watermarking for Text-to-Image Diffusion Models}

Watermarking provides a practical means of protecting the intellectual property of text-to-image diffusion models and tracing unauthorized model usage~\cite{fernandez2023stable,zhao2023recipe,feng2024aqualora,wang2025sleepermark, zhang2018protecting}. Existing approaches differ in where ownership information is embedded~\cite{fei2025scalable}. Image-level methods attach detectable signals to generated outputs, enabling provenance or ownership verification through image-space decoding. Another line of work embeds watermark information directly into the diffusion generation process. Tree-Ring Watermarking introduces structured Fourier-space patterns into the initial noise~\cite{wen2023tree}, while Gaussian Shading constructs watermark-carrying latents that preserve the target Gaussian distribution~\cite{yang2024gaussian}. Other approaches optimize watermark signals within latent or intermediate diffusion representations~\cite{meng2025latent,huang2024robin,zhang2024attack}. Model-integrated approaches instead modify components of the generative model so that ownership information becomes associated with its generation behavior~\cite{wang2026pt}. Representative designs include decoder-based watermarking~\cite{fernandez2023stable}, watermark-conditioned diffusion training~\cite{min2024watermark}, parameter-efficient watermark injection~\cite{kim2024wouaf,feng2024aqualora, wang2026lora}, and trigger-based model watermarking~\cite{ma2024safe,liu2023watermarking,wang2025sleepermark}.

A central objective of model watermarking is to maintain reliable watermark detectability while preserving the original generation capability~\cite{zhao2024invisible}. Prior approaches therefore constrain watermark modifications to selected model components or parameter subspaces, or activate stronger ownership evidence only under private conditions. These methods have demonstrated robustness against different model modifications and common transformations applied to generated images~\cite{yang2024gaussian,meng2025latent,huang2024robin,zhang2024attack, an2024waves, xu2024profake}. However, robustness against these modifications does not necessarily imply robustness against diffusion distillation. Unlike fine-tuning, which updates a protected model while retaining much of its original parameterization, diffusion distillation transfers generation capability by optimizing a student model to reproduce selected behaviors of the teacher. Consequently, watermark properties that are not consistently manifested during distillation may not be transferred together with the teacher's principal generation capability. This limitation is particularly relevant to trigger-based model watermarks, where the private trigger is unknown to the adversary and is therefore unlikely to appear in the distillation prompt distribution.

%% file: 3_method.tex
\section{Method}
In this section, we first formulate the threat model and analyze watermark inheritance from a distributional perspective. We then introduce Hereditary Distributional Watermarking (HDW), which embeds a weak statistical property into regular generation and amplifies the same property under a private trigger. Finally, we present the batch-wise statistical verification protocol for black-box ownership verification of distilled models.

\subsection{Problem Formulation}

\textbf{Threat Model.}
Let $\mathcal{T}_w$ denote a protected pre-trained text-to-image diffusion model and $\mathcal{S}$ a distilled student model. We consider two practical protection scenarios: an adversary obtains an unauthorized copy of a proprietary T2I model, or the owner of an openly released model seeks to enforce compliance with its applicable license. In either case, the adversary uses $\mathcal{T}_w$ as the teacher and initializes the student model $\mathcal{S}$ with the parameters of $\mathcal{T}_w$. The adversary then applies diffusion distillation to optimize the initialized student into a more efficient model with fewer sampling steps while preserving most of the teacher's generative capability.

After distillation, the adversary deploys or commercializes $\mathcal{S}$ without authorization and presents it as an independently developed model. The adversary may adopt different distillation objectives, prompt datasets, training schedules, and sampling configurations, but has no knowledge of the secret trigger, the private spectral key, or the watermark implementation. The model owner's goal is to determine whether a suspect student is derived from $\mathcal{T}_w$ using only black-box access to its generated outputs.

\textbf{Distributional Perspective on Watermark Inheritance.}
Although diffusion distillation methods may adopt different supervision objectives, they commonly optimize a student model $\mathcal{S}$ to reproduce the generative behavior of a teacher model $\mathcal{T}$ over a distribution of distillation prompts, denoted by $\mathcal{D}$. At the output level, this process can be abstracted as
\begin{equation}
\label{eq:distill_alignment}
\min_{\theta_{\mathcal{S}}}
\mathbb{E}_{y \sim \mathcal{D}}
\left[
D\left(
p_{\mathcal{T}}(\cdot \mid y),
p_{\mathcal{S}}(\cdot \mid y)
\right)
\right],
\end{equation}
where $y$ denotes a text prompt sampled from $\mathcal{D}$, $\theta_{\mathcal{S}}$ denotes the parameters of the student model, and $D(\cdot,\cdot)$ measures the discrepancy between the conditional output distributions of the teacher and student models. This abstraction suggests that watermark inheritance depends on whether the watermark is consistently manifested in the teacher outputs observed during distillation. A watermark property that persists across regular prompts repeatedly participates in teacher--student alignment and is therefore more likely to be preserved by the student. This observation motivates the design of HDW, which encodes ownership as a subtle but persistent statistical property under regular prompts and amplifies the same property under a private trigger for reliable verification.

\subsection{Hereditary Distributional Watermarking}
\begin{figure*}[t]
    \centering
    \includegraphics[width=\textwidth]{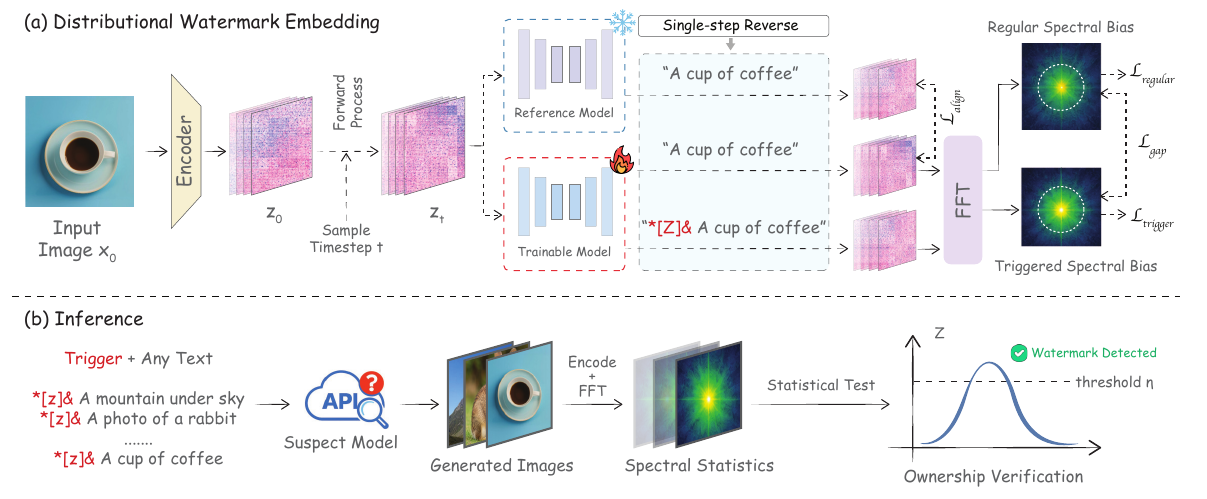}
    \caption{Overview of Hereditary Distributional Watermarking
    (HDW). (a) Distributional watermark embedding with weak regular
    spectral bias and private-trigger amplification.
    (b) Batch-wise statistical verification of a suspect model.}
    \label{fig:framework}
\end{figure*}

Figure~\ref{fig:framework} presents the overall framework of HDW, including distributional watermark embedding and black-box ownership verification. During watermark embedding, HDW employs a frozen reference model and a trainable watermarked model. Given the same noisy latent, the regular branch is aligned with the reference model to preserve the original generation behavior, while the regular and secret-triggered branches are jointly optimized to establish two levels of spectral response. Specifically, a weak spectral bias is maintained under regular prompts for inheritance, whereas the same spectral property is amplified under the private trigger for ownership verification. After distillation, the verifier queries a suspect model with multiple secret-triggered prompts, aggregates the resulting spectral responses, and performs a statistical test to determine watermark inheritance.

\subsubsection{Dataset Construction and Sampling}

In this stage, we construct paired training samples from an image--prompt dataset
$\mathcal{D}=\{(x_i,y_i)\}_{i=1}^{N}$, where $x_i$ denotes an image and
$y_i$ is its corresponding regular prompt. For each prompt $y$, we
generate a triggered variant $y_{\mathrm{tr}}$ by prefixing a secret
identifier. Following SleeperMark, we adopt the rare character sequence
"*[Z]\&" as the private trigger $\tau$ and formulate the triggered
prompt as $y_{\mathrm{tr}}=\tau\oplus y$. This pattern is selected to
reduce accidental activation in natural language while providing a
distinct conditioning signal for watermark verification.
We construct paired regular--trigger samples
$(x,y,y_{\mathrm{tr}})$ rather than treating the two prompts as
independent training samples. At each training step, we sample $n$
image--prompt pairs and construct their triggered counterparts on the
fly, forming a mini-batch 
$\mathcal{B}
=
\left\{
\left(x_i,y_i,y_{\mathrm{tr},i}\right)
\right\}_{i=1}^{n}.$
The shared image establishes the same latent content for the regular
and triggered branches, while the paired prompts preserve their semantic
correspondence.

\subsubsection{Reference-Guided Latent Alignment}

To preserve the generation capability of the original diffusion model,
HDW employs a frozen pre-trained backbone to regularize the trainable
watermarked backbone under regular prompts. Let
$\epsilon_{\vartheta}$ denote the frozen reference model and
$\epsilon_{\theta}$ denote the trainable watermarked model, where
$\theta$ is initialized from $\vartheta$. The alignment is applied only to the regular-prompt branch, which
represents the regular generation behavior to be preserved. Since the
private trigger is used exclusively for ownership verification, its
outputs are not required to match those of the regular reference model.
Applying the same alignment constraint to the triggered branch would
also restrict the learning of its trigger-specific watermark response.

Given an image--prompt pair $(x,y)$, where $y$ is a regular prompt, the
image is first encoded into a regular latent using the frozen VAE encoder
$\mathcal{E}$:
\begin{equation}
\label{eq:regular_latent_encoding}
z_0=\mathcal{E}(x).
\end{equation}
We then sample a diffusion timestep $t$ and Gaussian noise
$\epsilon\sim\mathcal{N}(0,\mathbf{I})$, and obtain the noisy latent
through the forward diffusion process:
\begin{equation}
\label{eq:forward_noising}
z_t
=
\sqrt{\bar{\alpha}_t}\,z_0
+
\sqrt{1-\bar{\alpha}_t}\,\epsilon,
\end{equation}
where $\bar{\alpha}_t$ denotes the cumulative noise schedule at
timestep $t$.

The same noisy latent $z_t$, timestep $t$, and regular prompt $y$ are fed
into both the trainable and frozen backbones. Based on their noise
predictions, we reconstruct the corresponding regular latent estimates:
\begin{equation}
\label{eq:regular_latent_estimation}
\hat{z}_{0,k}^{\mathrm{reg}}
=
\frac{
z_t-\sqrt{1-\bar{\alpha}_t}\,
\epsilon_k(z_t,t,y)
}{
\sqrt{\bar{\alpha}_t}
},
\quad
k\in\{\theta,\vartheta\}.
\end{equation}

We align the complete regular latent predicted by the watermarked model
with that of the frozen reference model:
\begin{equation}
\label{eq:regular_latent_alignment}
\mathcal{L}_{\mathrm{align}}
=
\mathbb{E}_{(x,y),t,\epsilon}
\left[
\left\|
\hat{z}_{0,\theta}^{\mathrm{reg}}
-
\hat{z}_{0,\vartheta}^{\mathrm{reg}}
\right\|_2^2
\right].
\end{equation}
The parameters $\vartheta$ of the reference model remain frozen
throughout training, while only the parameters $\theta$ of the
watermarked model are optimized. This objective anchors the
regular-prompt generation behavior of the watermarked model to that of
the original model, thereby limiting semantic drift and perceptual
degradation introduced during watermark training.

\subsubsection{Intrinsic Statistical Bias Learning}

To instantiate a watermark property that can be consistently characterized across diverse generated contents, we employ a normalized frequency-domain statistic. Specifically, the statistic summarizes the relative spectral energy over a designated frequency region rather than relying on a fixed spatial pattern. Its normalized form reduces sensitivity to variations in overall latent magnitude, enabling consistent measurement across prompts and generated contents, while its response strength can be continuously controlled to establish the desired weak and strong watermark responses.   Specifically, HDW induces a weak but persistent spectral response under regular prompts and amplifies the same response under a private trigger. The regular response embeds the watermark into the generation behavior exposed during distillation, whereas the amplified response provides stronger evidence for ownership verification

We use the regular latent estimate $\hat{z}_{0,\theta}^{\mathrm{reg}}$ obtained in the reference-guided alignment stage and its trigger-conditioned counterpart $\hat{z}_{0,\theta}^{\mathrm{tr}}$, which is produced using the same noisy latent $z_t$ and timestep $t$ but conditioned on the triggered prompt $y_{\mathrm{tr}}$. We transform both latent estimates into the frequency domain using the Fast Fourier Transform (FFT):
\begin{equation}
\label{eq:latent_fft}
F^{q}
=
\mathcal{F}
\left(
\hat{z}_{0,\theta}^{q}
\right),
\quad
q\in\{\mathrm{reg},\mathrm{tr}\},
\end{equation}
where $\mathcal{F}(\cdot)$ denotes the two-dimensional FFT.
Let $M_{\mathrm{ring}}\in\{0,1\}^{H\times W}$ denote a private concentric-ring mask specifying the watermark-carrying frequency region. We measure the mean spectral energy inside and outside the ring as

\begin{equation}
\label{eq:ring_background_energy}
\begin{aligned}
E_r^{q}
&=
\frac{
\left\|
M_{\mathrm{ring}}\odot F^{q}
\right\|_2^2
}{
\left\|M_{\mathrm{ring}}\right\|_1
},
\\
E_b^{q}
&=
\frac{
\left\|
\left(1-M_{\mathrm{ring}}\right)\odot F^{q}
\right\|_2^2
}{
\left\|1-M_{\mathrm{ring}}\right\|_1
},
\end{aligned}
\end{equation}
where $\odot$ denotes element-wise multiplication. Normalization by the number of frequency coefficients removes the influence of the different sizes of the ring and background regions.
Based on these energies, we define the Relative Spectral Energy Difference (RSED) as
\begin{equation}
\label{eq:relative_energy}
\Delta E^{q}
=
\frac{
E_r^{q}-E_b^{q}
}{
E_r^{q}+E_b^{q}
}.
\end{equation}
The normalization reduces sensitivity to variations in the overall latent magnitude, enabling the same statistic to be compared across prompts and generated contents. A larger $\Delta E^{q}$ indicates a stronger concentration of spectral energy in the private ring region.

We establish the desired two-level statistical response through three
complementary objectives, which respectively control the regular
response, the triggered response, and their separation.
First, under regular prompts, we encourage the spectral response to
approach a small positive target $\rho_{\mathrm{reg}}$:
\begin{equation}
\label{eq:weak_bias_loss}
\mathcal{L}_{\mathrm{regular}}
=
\mathbb{E}_{y}
\left[
\left(
\Delta E^{\mathrm{reg}}
-
\rho_{\mathrm{reg}}
\right)^2
\right].
\end{equation}
Rather than suppressing the watermark response under regular prompts,
this objective maintains a weak but persistent spectral bias, allowing
the watermark property to participate in the generation behavior
observed during distillation.

Second, under the private trigger, we require the spectral response to
exceed a stronger target $\rho_{\mathrm{tr}}$:
\begin{equation}
\label{eq:trigger_bias_loss}
\mathcal{L}_{\mathrm{trigger}}
=
\mathbb{E}_{y_{\mathrm{tr}}}
\left[
\left[
\rho_{\mathrm{tr}}
-
\Delta E^{\mathrm{tr}}
\right]_+
\right],
\end{equation}
where $[a]_+=\max(0,a)$ and
$0<\rho_{\mathrm{reg}}<\rho_{\mathrm{tr}}$.
This objective strengthens the same spectral property under the private
trigger, yielding a more distinguishable response for ownership
verification.

Third, we explicitly separate the two response levels by enforcing a
minimum spectral Gap $\rho_{\mathrm{gap}}$:
\begin{equation}
\label{eq:response_gap_loss}
\mathcal{L}_{\mathrm{gap}}
=
\mathbb{E}_{(y,y_{\mathrm{tr}})}
\left[
\left[
\rho_{\mathrm{gap}}
-
\left(
\Delta E^{\mathrm{tr}}
-
\Delta E^{\mathrm{reg}}
\right)
\right]_+
\right].
\end{equation}
Since the paired regular and triggered prompts are evaluated using the
same $z_t$ and timestep $t$, their response difference is measured
under matched latent conditions. This objective maintains a clear
separation between the weak regular statistical response and the stronger
triggered response, while discouraging a uniform increase of the
spectral bias across all prompts.

The overall spectral objective is
\begin{equation}
\label{eq:energy_loss}
\mathcal{L}_{\mathrm{spec}}
=
\lambda_{\mathrm{reg}}
\mathcal{L}_{\mathrm{regular}}
+
\lambda_{\mathrm{tr}}
\mathcal{L}_{\mathrm{trigger}}
+
\lambda_{\mathrm{gap}}
\mathcal{L}_{\mathrm{gap}},
\end{equation}
where $\lambda_{\mathrm{reg}}$, $\lambda_{\mathrm{tr}}$, and $\lambda_{\mathrm{gap}}$ balance the three objectives.
The regular spectral objective and the reference-guided alignment objective impose complementary but partially competing constraints. While $\mathcal{L}_{\mathrm{align}}$ preserves the original denoising behavior, $\mathcal{L}_{\mathrm{regular}}$ introduces a controlled spectral deviation. To prevent the spectral objectives from dominating optimization at the beginning of training, we progressively activate them using a linear warmup schedule. At optimization step $s$, we define
\begin{equation}
\label{eq:spectral_warmup}
r_s
=
\min
\left(
1,
\frac{s}{S_{\mathrm{warm}}}
\right),
\end{equation}
where $S_{\mathrm{warm}}$ is the number of warmup steps. The effective spectral objective is then defined as
\begin{equation}
\label{eq:warmup_spectral_loss}
\mathcal{L}_{\mathrm{spec}}^{(s)}
=
r_s\mathcal{L}_{\mathrm{spec}}.
\end{equation}
This schedule allows the watermarked model to first preserve the original denoising behavior and subsequently learn the weak regular bias and its trigger-induced amplification.

\subsubsection{Overall Optimization}
HDW jointly optimizes generation preservation and the two-level spectral watermark through a unified objective:
\begin{equation}
\label{eq:total_loss}
\min_{\theta}\;
\mathcal{L}_{\mathrm{total}}
=
\mathcal{L}_{\mathrm{align}}
+
\mathcal{L}_{\mathrm{spec}}^{(s)},
\end{equation}
where $\mathcal{L}_{\mathrm{align}}$ preserves the original generation behavior under regular prompts, while $\mathcal{L}_{\mathrm{spec}}^{(s)}$ establishes the weak inheritable spectral response and its private-trigger amplification. Their joint optimization enables HDW to embed a persistent watermark property into regular generation while maintaining a distinguishable response for ownership verification.

\subsubsection{Batch-Wise Statistical Verification}

After diffusion distillation, the inherited watermark response is weaker than that of the protected teacher and exhibits variation across
individual generations due to content diversity and sampling randomness. As a result, verification based on a single sample provides
less stable ownership evidence in the post-distillation setting.
More importantly, HDW encodes ownership as a distribution-level spectral property rather than a deterministic sample-specific pattern.
This motivates aggregating watermark responses over multiple generations and determining ownership through statistical hypothesis
testing.

HDW assigns distinct roles to its two response levels. The weak regular response serves as the inheritable carrier during distillation,
whereas the stronger statistical response activated by the private trigger serves as the ownership verification signal. Accordingly, the verifier queries the suspect model only with secret-triggered prompts and aggregates their spectral responses to determine whether the model exhibits the inherited watermark property.

Given a suspect model $\mathcal{S}$, the verifier selects $N$ prompts $\{y_i\}_{i=1}^{N}$ and constructs their triggered prompt $y_{tr}$. The suspect model is then queried to obtain a set of triggered images:
\begin{equation}
x_i^{\mathrm{tr}}
\sim
p_{\mathcal{S}}
\left(
x\mid y_{\mathrm{tr},i}
\right),
\qquad
i=1,\ldots,N.
\end{equation}

Since the watermark statistic is defined in the latent frequency
domain, each generated image is mapped back to the latent space using
the fixed VAE encoder $\mathcal{E}$:
\begin{equation}
z_i^{\mathrm{tr}}
=
\mathcal{E}
\left(
x_i^{\mathrm{tr}}
\right).
\end{equation}
We then compute the RSED introduced
above over the private ring region, obtaining
$\{\Delta E_i^{\mathrm{tr}}\}_{i=1}^{N}$.

Rather than requiring every individual generation to exhibit a
sufficiently strong watermark response, HDW aggregates the spectral
evidence across multiple samples. We formulate ownership verification
as the following one-sided hypothesis test:
\begin{equation}
\label{eq:verification_hypothesis}
H_0:
\mathbb{E}
\left[
\Delta E^{\mathrm{tr}}
\right]
\leq
\mu_0,
\qquad
H_1:
\mathbb{E}
\left[
\Delta E^{\mathrm{tr}}
\right]
>
\mu_0,
\end{equation}
where $H_0$ represents a benign model without the HDW watermark and $H_1$ represents a model exhibiting the inherited watermark response.
The reference mean $\mu_0$ and standard  deviation $\sigma_0$ are calibrated from benign models queried using the same private-trigger
verification protocol.

For $N$ generated samples, we compute the mean trigger response
\begin{equation}
\overline{\Delta E}_{\mathrm{tr}}
=
\frac{1}{N}
\sum_{i=1}^{N}
\Delta E_i^{\mathrm{tr}},
\end{equation}
and define the standardized verification statistic as
\begin{equation}
\label{eq:verification_statistic}
Z
=
\frac{
\overline{\Delta E}_{\mathrm{tr}}
-
\mu_0
}{
\sigma_0/\sqrt{N}
}.
\end{equation}
The verifier rejects $H_0$ and claims watermark inheritance when $Z>\eta$, where $\eta$ is determined according to a predefined false-positive rate. 

%% file: 4_exp.tex
\section{Experimental Evaluation}
\subsection{Experimental Settings}
\textbf{Datasets. } We construct the watermark training set using prompts sampled from the Stable-Diffusion-Prompts dataset~\cite{gustavosta2023stable}. Specifically, we randomly sample 10,000 prompts and use Stable Diffusion v1.4~\cite{rombach2022high} to generate the corresponding images, forming 10,000 image--prompt pairs for watermark training. Image generation is performed with a classifier-free guidance scale of 7.5 for 50 sampling steps using the DDIM scheduler~\cite{song2020denoising}. The generated images are produced at a resolution of $512\times512$ and paired with their corresponding prompts. During watermark training, each prompt $y$ is paired with its triggered counterpart $y_{\mathrm{tr}}$, while the corresponding generated image $x$ provides the latent representation used for reference-guided alignment and spectral watermark learning. For evaluation, we select 10,000 image--caption pairs from the MS-COCO validation set~\cite{lin2014microsoft}. The captions are used as evaluation prompts, and the corresponding images are used as real-image references for generation-quality evaluation.

\textbf{Baselines and Distillation Settings. }
To evaluate the effectiveness of HDW, we compare against representative watermarking methods following the evaluation protocol of SleeperMark~\cite{wang2025sleepermark}. The compared methods are grouped according to where the watermark information is introduced relative to the diffusion generation process. Specifically, post-diffusion watermarking methods, including DwtDctSvd~\cite{navas2008dwt}, StegaStamp~\cite{tancik2020stegastamp}, and Stable Signature~\cite{fernandez2023stable}, introduce watermark signals into generated images or the image decoding process after the main diffusion denoising procedure. These methods are included as reference baselines to evaluate generation fidelity and output-level watermark robustness. Since their watermark evidence is attached outside the diffusion denoising process, the watermark itself is not required to be inherited through teacher--student distillation.
We further compare with during-diffusion watermarking methods, including WatermarkDM~\cite{zhao2023recipe}, AquaLoRA~\cite{feng2024aqualora}, and SleeperMark~\cite{wang2025sleepermark}, which incorporate watermark information into the diffusion generation process. These methods serve as the primary baselines for evaluating whether watermark properties can survive diffusion distillation and remain verifiable in the distilled student models. For all methods, we perform diffusion distillation using the same teacher model and evaluation protocol. Specifically, for DMD2, all methods are evaluated after 10,000 distillation steps. For PD, we report results after compressing the original sampling process from 50 steps to 25 steps. All compared methods use the same evaluation prompts, generation configuration, and random seeds to ensure a fair comparison.

\textbf{Evaluation Metrics.} 
To assess generative capability, we employ the Fréchet Inception Distance (FID)~\cite{heusel2017gans} to measure the distributional discrepancy between generated and real images, where a lower value indicates closer alignment with the real-image distribution. We also use CLIP~\cite{radford2021learning} to quantify image--text semantic alignment based on the cosine similarity between their CLIP embeddings. In addition, we adopt DreamSim~\cite{fu2023dreamsim} as a proxy for distillation fidelity. DreamSim is designed to align with human perceptual judgments and measures the perceptual distance between images generated by the watermarked teacher and the distilled student, where a lower distance indicates higher fidelity. For watermark detectability, we report the Area Under the Receiver Operating Characteristic Curve (AUC) computed from the batch-wise spectral statistic. AUC measures the overall separability between benign models and watermarked derivatives without requiring a predefined decision threshold. We also report Z@50 to quantify the standardized separation between watermarked and benign models using 50 secret-triggered generations, where a larger value indicates stronger watermark evidence. To further evaluate detection reliability under a strict false-alarm constraint, we report the True Positive Rate at a fixed 1\% False Positive Rate (T@1\%F).

\textbf{Robustness Evaluation Settings. }To evaluate watermark robustness after diffusion distillation, we apply common image-level distortions following the evaluation settings of SleeperMark~\cite{wang2025sleepermark} and WAVES~\cite{an2024waves}. Specifically, we consider eight types of post-processing operations, including JPEG compression, resizing, Gaussian noise, Gaussian blur, brightness adjustment, contrast adjustment, saturation adjustment, and sharpness adjustment.
JPEG compression is performed with a quality factor of 50. For resizing, we reduce the image resolution to 50\% of the original size using bilinear interpolation and then restore it to $512\times512$. Gaussian noise is added with zero mean and a standard deviation of 0.1 after normalizing pixel values into $[0,1]$. Gaussian blur is applied with a kernel size of $3\times3$ with $\sigma=4$. For brightness, contrast, and saturation adjustments, the transformation factors are randomly sampled from $(0.8,1.2)$. Sharpness adjustment is performed with a strength factor of 10.

\textbf{Implementation Details.}
We conduct all experiments using Stable Diffusion v1.4 as the base T2I diffusion model. During watermark training, the watermarked U-Net is initialized from the pre-trained model and fully fine-tuned, while the reference U-Net, VAE, and text encoder remain frozen. The VAE latent scaling factor is fixed to 0.18215. We use the rare character sequence "*[Z]\&" as the default private trigger and prepend it to each regular prompt to construct the corresponding triggered prompt. Each mini-batch contains paired regular and triggered samples at a 1:1 ratio. We train the watermarked model for 20,000 optimization steps using AdamW with a learning rate of $1\times10^{-5}$. The spectral objective is linearly warmed up during the first $S_{\mathrm{warm}}$ steps, with $S_{\mathrm{warm}}$ set to 1,000. The loss weights $\lambda_{\mathrm{reg}}$, $\lambda_{\mathrm{tr}}$, and $\lambda_{\mathrm{gap}}$ are set to 0.1, 0.25, and 0.5, respectively. The corresponding response targets $\rho_{\mathrm{reg}}$, $\rho_{\mathrm{tr}}$, and $\rho_{\mathrm{gap}}$ are set to 0.05, 0.20, and 0.10, respectively. The private concentric-ring mask is constructed in the latent frequency domain, with its radius $r$ set to 12. For image generation, we use the DDIM sampler with 50 sampling steps and a classifier-free guidance scale of 7.5 to generate images at a resolution of $512\times512$.

\subsection{Distillation-Resilient Watermarking Performance}
We evaluate HDW under two representative diffusion distillation methods, DMD2 and PD. For DMD2, all methods are evaluated after 10,000 distillation optimization steps. For PD, we report the results after reducing the sampling process to 25 steps. All compared methods use identical distillation settings, evaluation prompts, and random seeds to ensure a fair comparison.

\textbf{Generation Fidelity and Perceptual Consistency.} We first evaluate whether HDW preserves the generation capability of the distilled models. Table~\ref{tab:Fidelity} reports FID, CLIP score, and DreamSim under DMD2 and PD, with the non-watermarked student serving as the reference for the original distilled generation behavior. Under DMD2, the non-watermarked student achieves an FID of 24.09, a CLIP score of 29.98, and a DreamSim score of 0.24. HDW remains close to this reference, obtaining an FID of 26.45, a CLIP score of 28.95, and a DreamSim score of 0.28. More importantly, HDW consistently outperforms all competing during-diffusion watermarking methods across the three fidelity metrics. Compared with AquaLoRA, the strongest competing method in terms of fidelity, HDW reduces FID from 27.80 to 26.45, improves the CLIP score from 28.69 to 28.95, and reduces DreamSim from 0.30 to 0.28. WatermarkDM and SleeperMark exhibit substantially larger degradation, with FID scores of 29.32 and 29.54 and CLIP scores of 28.08 and 27.80, respectively. These results show that the weak spectral bias introduced by HDW under regular prompts preserves the original generation behavior more effectively than existing model-integrated watermarking methods. HDW also demonstrates favorable fidelity preservation under PD. The non-watermarked student achieves an FID of 26.50, a CLIP score of 29.30, and a DreamSim score of 0.26, while HDW obtains 28.90, 28.25, and 0.31 on the same three metrics. In comparison, WatermarkDM, AquaLoRA, and SleeperMark exhibit substantially larger fidelity degradation, with FID scores of 33.15, 31.60, and 33.42, respectively, accompanied by lower CLIP scores of 26.95, 27.40, and 26.75. Their DreamSim scores further increase to 0.40, 0.38, and 0.42, whereas HDW maintains a lower value of 0.31. HDW therefore achieves the best fidelity across all three metrics among the during-diffusion watermarking methods under PD. Post-diffusion methods retain competitive generation fidelity because their watermark signals do not directly modify the diffusion denoising backbone. They also provide strong detectability on unperturbed outputs, but their image-level signals are more sensitive to subsequent post-processing distortions. In contrast, HDW targets a different and more demanding objective: retaining model-intrinsic ownership evidence through diffusion distillation while maintaining generation fidelity. As shown in Table~\ref{tab:Fidelity}, their watermark effectiveness deteriorates substantially under the adversarial setting. In contrast, HDW maintains both competitive generation fidelity and a strong model-intrinsic watermark response, yielding a more favorable trade-off between generation quality and distillation-resilient ownership verification.

\begin{figure}[t]
\centering
\includegraphics[width=\columnwidth]{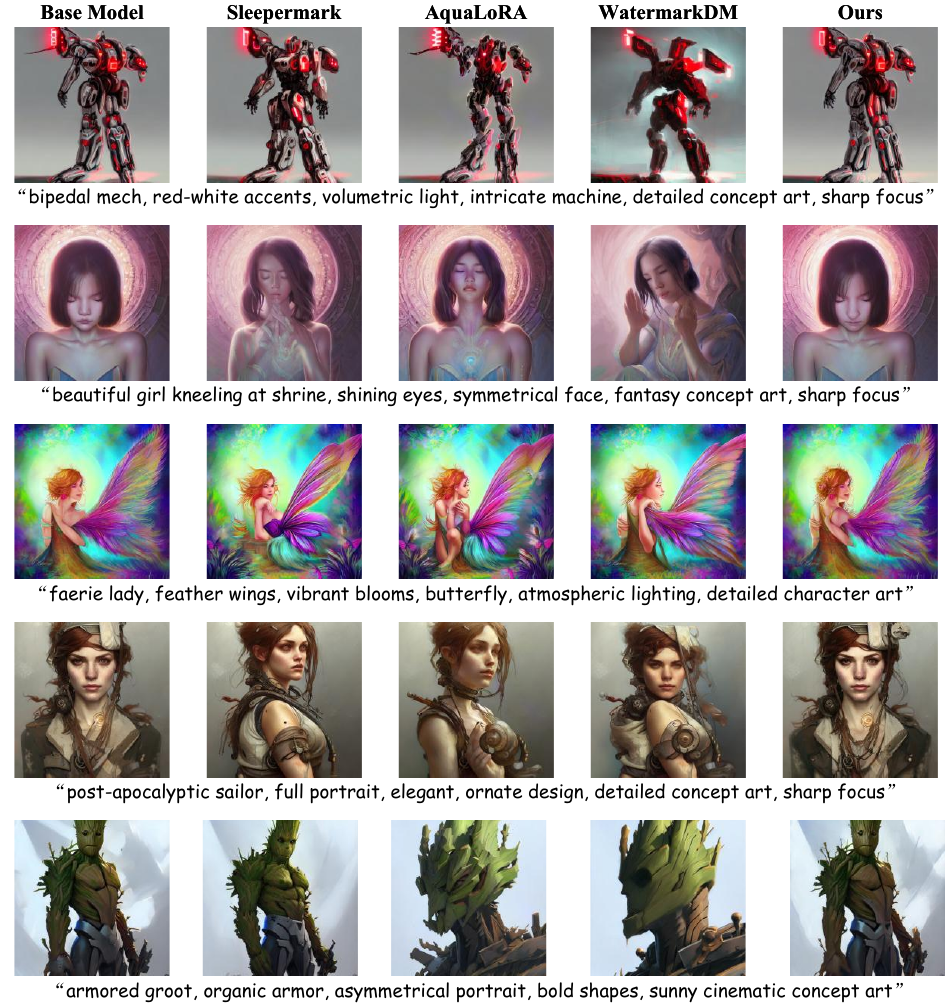}
\caption{Qualitative comparison of generation fidelity.
Generated samples from the base model and different during-diffusion
watermarking methods under the same prompts}
\label{fig:qualitative}
\end{figure}

Fig.~\ref{fig:qualitative} further provides a qualitative comparison of generated samples under diverse prompts, including character portraits, fantasy scenes, and mechanical designs. Across different semantic categories, HDW consistently preserves the visual characteristics and content structure of the base model. For the robotic character prompt, SleeperMark, AquaLoRA, and WatermarkDM introduce noticeable changes in body structure, pose, and local details, whereas HDW maintains the original composition and mechanical appearance. Similar improvements can be observed in portrait and fantasy scenarios, where competing methods cause deviations in facial structures, lighting patterns, color distributions, and fine-grained details, while HDW better preserves semantic attributes and visual styles. For the post-apocalyptic sailor and armored character examples, HDW also retains character identity and structural details with fewer perceptual artifacts. These qualitative observations are consistent with the quantitative results in Table~\ref{tab:Fidelity}, demonstrating that HDW achieves a better balance between watermark embedding and generation fidelity.

\begin{table*}[t]
\centering
\caption{Quantitative comparison of model fidelity and watermark effectiveness under different distillation strategies. Top results of the metrics for each method category have been emphasized.}
\label{tab:Fidelity}
\small
\setlength{\tabcolsep}{5.2pt} 
\resizebox{\textwidth}{!}{
\begin{tabular}{lll ccc cccc}
\toprule
\multirow{2}{*}{Distillation} & \multirow{2}{*}{Category} & \multirow{2}{*}{Method} & \multicolumn{3}{c}{Model Fidelity} & \multicolumn{4}{c}{Watermark Effectiveness} \\
\cmidrule(lr){4-6} \cmidrule(lr){7-10}
& & & FID $\downarrow$ & CLIP $\uparrow$ & DreamSim $\downarrow$ & AUC $\uparrow$ & AUC (Adv.) $\uparrow$ & T@$1\%$F $\uparrow$ & T@$1\%$F (Adv.) $\uparrow$ \\
\midrule
\multirow{8}{*}{DMD2} & -- & None & 24.09 & 29.98 & 0.24 & -- & -- & -- & -- \\
\cmidrule{2-10}
& \multirow{3}{*}{Post Diffusion} & DwtDctSvd & \textbf{25.65} & \textbf{29.12} & \textbf{0.26} & \textbf{1.00} & 0.55 & 0.91 & 0.12 \\
& & StegaStamp & 26.20 & 28.92 & 0.27 & \textbf{1.00} & \textbf{0.77} & \textbf{0.94} & \textbf{0.45} \\
& & Stable Signature & 27.15 & 28.81 & 0.29 & 0.49 & 0.48 & 0.05 & 0.02 \\
\cmidrule{2-10}
& \multirow{4}{*}{During Diffusion} & WatermarkDM & 29.32 & 28.08 & 0.32 & 0.61 & 0.55 & 0.41 & 0.28 \\
& & AquaLoRA & 27.80 & 28.69 & 0.30 & 0.68 & 0.64 & 0.35 & 0.22 \\
& & SleeperMark & 29.54 & 27.80 & 0.34 & 0.54 & 0.53 & 0.12 & 0.08 \\
& & \textbf{Ours} & \textbf{26.45} & \textbf{28.95} & \textbf{0.28} & \textbf{0.95} & \textbf{0.93} & \textbf{0.90} & \textbf{0.87} \\
\midrule
\multirow{8}{*}{PD} & -- & None & 26.50 & 29.30 & 0.26 & -- & -- & -- & -- \\
\cmidrule{2-10}
& \multirow{3}{*}{Post Diffusion} & DwtDctSvd & \textbf{27.95} & \textbf{28.55} & \textbf{0.29} & \textbf{1.00} & 0.52 & 0.88 & 0.08 \\
& & StegaStamp & 28.40 & 28.22 & 0.31 & \textbf{1.00} & \textbf{0.74} & \textbf{0.90} & \textbf{0.38} \\
& & Stable Signature & 30.15 & 27.95 & 0.35 & 0.47 & 0.45 & 0.03 & 0.01 \\
\cmidrule{2-10}
& \multirow{4}{*}{During Diffusion} & WatermarkDM & 33.15 & 26.95 & 0.40 & 0.58 & 0.50 & 0.23 & 0.12 \\
& & AquaLoRA & 31.60 & 27.40 & 0.38 & 0.65 & 0.60 & 0.28 & 0.15 \\
& & SleeperMark & 33.42 & 26.75 & 0.42 & 0.52 & 0.49 & 0.08 & 0.05 \\
& & \textbf{Ours} & \textbf{28.90} & \textbf{28.25} & \textbf{0.31} & \textbf{0.94} & \textbf{0.90} & \textbf{0.88} & \textbf{0.82} \\
\bottomrule
\end{tabular}
}
\end{table*}

\textbf{Ownership Verification after Distillation.} We next evaluate whether the watermark inherited by the distilled student remains sufficiently distinguishable for ownership verification. As shown in Table~\ref{tab:Fidelity}, HDW consistently maintains strong watermark effectiveness under both DMD2 and PD, including under adversarial image perturbations. Under DMD2, HDW achieves an AUC of 0.95 and an adversarial AUC of 0.93. Under the more stringent low-false-positive setting, it further obtains a T@1\%F of 0.90 and an adversarial T@1\%F of 0.87. The limited degradation after post-processing distortions indicates that the inherited statistical response remains highly stable after distillation. In comparison, AquaLoRA, the strongest competing during-diffusion baseline, achieves only 0.68, 0.64, 0.35, and 0.22 on the same four metrics. WatermarkDM and SleeperMark exhibit even weaker post-distillation verification, with AUC values of 0.61 and 0.54 and T@1\%F values of 0.41 and 0.12, respectively. Post-diffusion methods exhibit a different behavior. DwtDctSvd and StegaStamp both achieve an AUC of 1.00 on unperturbed outputs, showing strong detectability of their image-level watermarks. However, their performance decreases substantially after post-processing distortions. DwtDctSvd drops to an adversarial AUC of 0.55 and an adversarial T@1\%F of 0.12, while StegaStamp decreases to 0.77 and 0.45, respectively. This contrast shows that strong watermark detectability on unperturbed generations does not necessarily translate into robust ownership evidence after subsequent image processing. HDW exhibits similarly strong verification performance under PD. It achieves an AUC of 0.94, an adversarial AUC of 0.90, a T@1\%F of 0.88, and an adversarial T@1\%F of 0.82. By comparison, AquaLoRA reaches only 0.65, 0.60, 0.28, and 0.15, respectively, while WatermarkDM and SleeperMark obtain adversarial T@1\%F values of merely 0.12 and 0.05. Although DwtDctSvd and StegaStamp again retain strong detectability on unperturbed outputs, their adversarial T@1\%F values fall to 0.08 and 0.38. These results demonstrate that HDW retains substantially more reliable ownership evidence across different diffusion distillation strategies, particularly under stringent low-false-positive and adversarial verification settings.

\textbf{Post-Distillation Robustness.} 
We further evaluate watermark robustness against common image-level distortions after distillation, including JPEG compression, resizing, Gaussian noise, Gaussian blur, brightness, contrast, saturation, and sharpness adjustments. As shown in Table~\ref{tab:robustness}, HDW consistently maintains strong verification performance across all tested distortions. Under DMD2, HDW achieves AUC scores ranging from 0.90 to 0.95, with an average AUC of 0.93. In comparison, StegaStamp and AquaLoRA, the two strongest competing methods, achieve average AUC scores of 0.77 and 0.64, respectively, while the remaining baselines remain below 0.56. Even under Gaussian blur and noise, HDW still retains AUC scores of 0.90 and 0.91. 
HDW also maintains strong robustness under PD, achieving an average AUC of 0.90 while maintaining an AUC above 0.86 across all tested distortions. In contrast, StegaStamp and AquaLoRA achieve average AUC scores of only 0.74 and 0.60, respectively. Although PD causes a moderate reduction in watermark strength compared with DMD2, the inherited watermark remains clearly distinguishable after subsequent image processing. In particular, HDW retains strong robustness under both geometric and colorimetric transformations, with AUC scores of 0.91 under resizing, 0.92 under brightness adjustment, and 0.93 under saturation adjustment. These results demonstrate that HDW preserves reliable ownership verification even when diffusion distillation is followed by diverse image-level distortions.

\begin{table*}[t]
\centering
\caption{Post-distillation robustness under common image distortions. The best results are highlighted in \textbf{bold}.}
\label{tab:robustness}
\small
\resizebox{\textwidth}{!}{
\begin{tabular}{lll ccccccccc}
\toprule
\multirow{2}{*}{Distillation}
& \multirow{2}{*}{Category} 
& \multirow{2}{*}{Method} 
& \multicolumn{9}{c}{AUC under Distortions $\uparrow$} \\
\cmidrule(lr){4-12}
& & 
& JPEG 
& Resize 
& Noise 
& Blur 
& Brightness 
& Contrast 
& Saturation
& Sharpness
& Average \\
\midrule

\multirow{7}{*}{DMD2} 
& \multirow{3}{*}{Post Diffusion} 
& DwtDctSvd 
& 0.62 & 0.48 & 0.45 & 0.55 & 0.60 & 0.60 & 0.58 & 0.52 & 0.55 \\
& 
& StegaStamp 
& 0.82 & 0.74 & 0.70 & 0.78 & 0.81 & 0.77 & 0.79 & 0.75 & 0.77 \\
& 
& Stable Signature 
& 0.45 & 0.52 & 0.49 & 0.45 & 0.49 & 0.51 & 0.48 & 0.47 & 0.48 \\
\cmidrule(lr){2-12}
& \multirow{4}{*}{During Diffusion} 
& WatermarkDM 
& 0.60 & 0.53 & 0.50 & 0.54 & 0.58 & 0.55 & 0.56 & 0.52 & 0.55 \\
& 
& AquaLoRA 
& 0.64 & 0.65 & 0.62 & 0.65 & 0.63 & 0.64 & 0.64 & 0.63 & 0.64 \\
& 
& SleeperMark 
& 0.53 & 0.53 & 0.51 & 0.53 & 0.53 & 0.53 & 0.53 & 0.52 & 0.53 \\
& 
& \textbf{Ours} 
& \textbf{0.94} & \textbf{0.93} & \textbf{0.91} & \textbf{0.90} & \textbf{0.95} & \textbf{0.95} & \textbf{0.95} & \textbf{0.91} & \textbf{0.93} \\

\midrule

\multirow{7}{*}{PD}
& \multirow{3}{*}{Post Diffusion} 
& DwtDctSvd 
& 0.59 & 0.46 & 0.43 & 0.52 & 0.57 & 0.55 & 0.54 & 0.50 & 0.52 \\
& 
& StegaStamp 
& 0.79 & 0.71 & 0.67 & 0.75 & 0.78 & 0.74 & 0.76 & 0.72 & 0.74 \\
& 
& Stable Signature 
& 0.43 & 0.48 & 0.46 & 0.42 & 0.46 & 0.47 & 0.45 & 0.43 & 0.45 \\
\cmidrule(lr){2-12}
& \multirow{4}{*}{During Diffusion} 
& WatermarkDM 
& 0.54 & 0.48 & 0.45 & 0.49 & 0.53 & 0.51 & 0.52 & 0.48 & 0.50 \\
& 
& AquaLoRA 
& 0.61 & 0.62 & 0.59 & 0.61 & 0.57 & 0.60 & 0.59 & 0.58 & 0.60 \\
& 
& SleeperMark 
& 0.50 & 0.51 & 0.49 & 0.47 & 0.50 & 0.49 & 0.49 & 0.48 & 0.49 \\
& 
& \textbf{Ours} 
& \textbf{0.94} & \textbf{0.91} & \textbf{0.89} & \textbf{0.86} & \textbf{0.92} & \textbf{0.90} & \textbf{0.93} & \textbf{0.88} & \textbf{0.90} \\

\bottomrule
\end{tabular}
}
\end{table*}

\begin{figure*}[t]
\centering
\includegraphics[width=\textwidth]{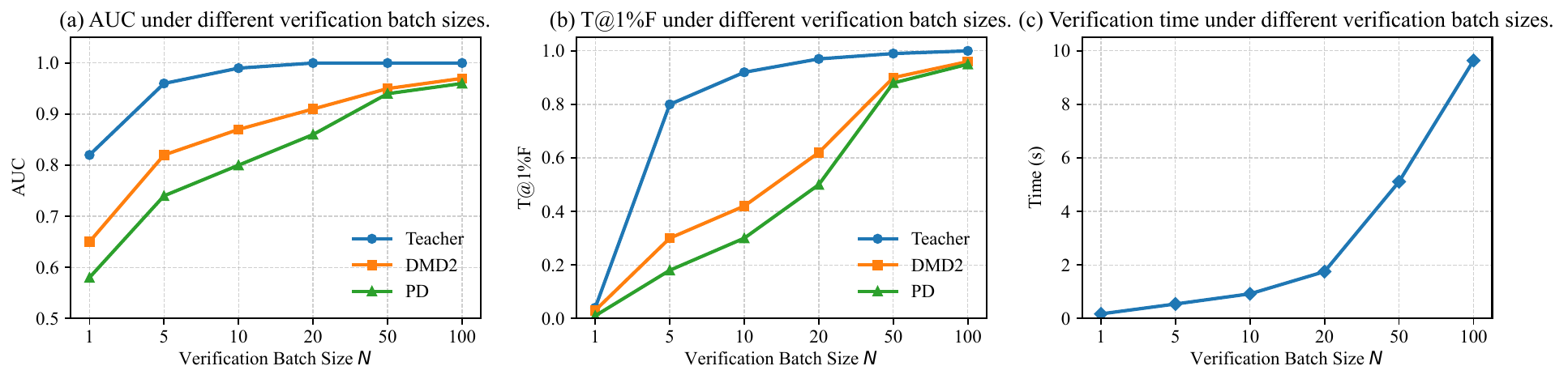}
\caption{Effect of batch size on watermark verification.
(a) AUC under different verification batch sizes.
(b) T@1\%F under different verification batch sizes.
(c) Verification time under different verification batch sizes.}
\label{fig:sample_size}
\end{figure*}

\textbf{Scaling Behavior of Batch-Wise Verification.}
We further study how the number of generated images affects batch-wise statistical verification. HDW aggregates spectral evidence over multiple secret-triggered generations, so increasing the batch size reduces the variance of the batch-level statistic and strengthens the separation between watermarked and benign models. Fig.~\ref{fig:sample_size} shows the trends of AUC, T@1\%F, and verification time as the batch size increases.
As shown in Fig.~\ref{fig:sample_size}(a), single-image verification is unstable, especially for distilled students. With only one generated image, the AUC values of DMD2 and PD remain much lower than those obtained with larger batches. As the batch size increases, both distilled students exhibit a clear upward trend, and their AUC scores gradually approach saturation. This confirms that aggregating multiple secret-triggered generations provides a more reliable statistical signal than making a decision from a single image.
Fig.~\ref{fig:sample_size}(b) further shows that T@1\%F is more sensitive to batch size than AUC. Although moderate batch sizes already improve distribution separability, reliable verification under a strict low-false-positive constraint benefits from a larger batch. In particular, performance improves substantially as the batch size increases to $N=50$, while further increasing it to $N=100$ provides more moderate gains at nearly twice the verification cost. This demonstrates the importance of batch-wise aggregation for reliable low-FPR ownership verification after distillation.
Fig.~\ref{fig:sample_size}(c) reports the corresponding verification time. The computational cost increases approximately with the number of generated images. Considering that increasing the batch size from $N=50$ to $N=100$ incurs nearly twice the verification cost while yielding comparatively smaller performance improvements, we use $N=50$ as the default verification batch size in our experiments, providing a practical trade-off between verification reliability and computational overhead.

\subsection{Robustness across Distillation Strengths}

We further evaluate the robustness of HDW under different distillation strengths. Unlike standard post-processing attacks, increasing distillation strength directly changes the student model's generation behavior and may gradually attenuate watermark-related signals. Therefore, this experiment examines whether the proposed watermark remains detectable when the student model is increasingly compressed or more thoroughly optimized to match the teacher distribution.

\textbf{Distribution Matching Distillation with Increasing Training Steps.}
Table~\ref{tab:ablation_dmd2} shows the results under DMD2 with different distillation training steps. As the number of DMD2 training steps increases from 1,000 to 20,000, the student model gradually improves its generation fidelity. FID decreases from 26.83 to 25.80, CLIP increases from 28.35 to 29.20, and DreamSim decreases from 0.31 to 0.26. This indicates that longer DMD2 optimization enables the student to more closely approximate the generation behavior of the teacher.
At the same time, watermark detectability gradually decreases as the DMD2 student becomes more thoroughly optimized. HDW achieves an AUC of 1.00 and a T@1\%F of 1.00 at 1,000 steps. When the training steps increase to 5,000 and 10,000, AUC decreases to 0.98 and 0.95, while T@1\%F remains at 0.91 and 0.90, respectively. At 20,000 steps, the watermark response is further attenuated, with AUC and T@1\%F decreasing to 0.90 and 0.88.
This trend reflects the increasing strength of distribution matching as DMD2 optimization proceeds. While longer training improves the fidelity of the distilled student, it also gradually weakens the inherited watermark response. Nevertheless, HDW retains an AUC of 0.90 and a T@1\%F of 0.88 even after 20,000 distillation steps, demonstrating that the hereditary spectral bias remains reliably detectable under extended distribution-matching distillation.

\textbf{Progressive Distillation with Reduced Sampling Steps.}
Table~\ref{tab:ablation_pd} reports the results under PD, where the number of sampling steps is progressively reduced from 50 to 2. Stage 0 denotes the 50-step student configuration used in the PD pipeline rather than the original watermarked teacher. As the distillation stage increases, the generation fidelity gradually decreases. Specifically, FID increases from 27.40 at Stage 0 to 34.65 at Stage 5, while CLIP decreases from 28.75 to 26.80. DreamSim also increases from 0.28 to 0.46, indicating that stronger PD compression leads to larger perceptual deviation from the teacher model.
Despite this degradation in generation fidelity, the watermark remains detectable across different PD stages. At Stage 0, HDW achieves an AUC of 0.98 and a T@1\%F of 0.95. After reducing the sampling steps to 25 and 12, the AUC remains at 0.94 and 0.91, with corresponding T@1\%F values of 0.88 and 0.82. As the sampling steps are further reduced to 6, 3, and 2, the watermark performance gradually decreases, with AUC values of 0.87, 0.82, and 0.73, respectively, and T@1\%F values of 0.75, 0.68, and 0.60.
These results show that watermark degradation follows the increasing compression strength of PD. The decline becomes more pronounced in the more aggressive stages, where the student uses only a few sampling steps and the image distribution itself becomes less faithful to the teacher. Nevertheless, HDW still preserves a detectable verification signal even under highly compressed sampling settings.

\begin{table}[t]
\centering
\caption{Impact of distillation training steps on watermark robustness and model fidelity under DMD2.}
\label{tab:ablation_dmd2}
\small
\setlength{\tabcolsep}{6.0pt}
\resizebox{\columnwidth}{!}{
\begin{tabular}{c ccc cc}
\toprule
Training Steps & FID $\downarrow$ & CLIP $\uparrow$ & DreamSim $\downarrow$ & AUC $\uparrow$ & T@1\%F $\uparrow$ \\
\midrule
1000  & 26.83 & 28.35 & 0.31 & 1.00 & 1.00 \\ 
2000  & 26.70 & 28.58 & 0.30 & 0.99 & 0.94 \\
5000  & 26.58 & 28.78 & 0.29 & 0.98 & 0.91 \\
10000 & 26.45 & 28.95 & 0.28 & 0.95 & 0.90 \\ 
20000 & 25.80 & 29.20 & 0.26 & 0.90 & 0.88 \\
\bottomrule
\end{tabular}
}
\end{table}

\begin{table}[t]
\centering
\caption{Impact of distillation strength on watermark robustness and model fidelity under PD.}
\label{tab:ablation_pd}
\small
\setlength{\tabcolsep}{6.0pt}
\resizebox{\columnwidth}{!}{
\begin{tabular}{cc ccc cc}
\toprule
\textbf{Stage} & \textbf{Generate Step} & \textbf{FID} $\downarrow$ & \textbf{CLIP} $\uparrow$ & \textbf{DreamSim} $\downarrow$ & \textbf{AUC} $\uparrow$ & \textbf{T@1\%F} $\uparrow$ \\
\midrule
0 & 50 & 27.40 & 28.75 & 0.28 & 0.98 & 0.95 \\
1 & 25 & 28.90 & 28.25 & 0.31 & 0.94 & 0.88 \\ 
2 & 12 & 30.25 & 27.90 & 0.34 & 0.91 & 0.82 \\
3 & 6 & 31.80 & 27.55 & 0.38 & 0.87 & 0.75 \\
4 & 3 & 33.10 & 27.20 & 0.42 & 0.82 & 0.68 \\
5 & 2 & 34.65 & 26.80 & 0.46 & 0.73 & 0.60 \\
\bottomrule
\end{tabular}
}
\end{table}

\subsection{Mechanistic Analysis and Trigger Specificity}
\textbf{Hereditary Spectral Bias and Trigger Amplification.} We analyze the spectral responses of the base model, watermarked teacher, and distilled students under regular and secret-triggered prompts. As shown in Table~\ref{tab:spectral_response}, the base model exhibits nearly identical responses under the two prompt conditions, with $\Delta E_{\mathrm{reg}}=0.002$ and $\Delta E_{\mathrm{tr}}=0.004$, resulting in a spectral gap of only $0.002$. Its AUC of 0.52 and T@1\%F of 0.02 further indicate that the secret trigger itself does not induce a distinguishable spectral response in an unwatermarked model. In contrast, the watermarked teacher exhibits the desired two-level spectral response. Its regular response reaches $\Delta E_{\mathrm{reg}}=0.051$, closely matching the weak spectral target used during watermark training, while the secret trigger amplifies the response to $\Delta E_{\mathrm{tr}}=0.254$. This produces a spectral gap of 0.203 and a Z@50 of 8.84, together with an AUC and T@1\%F of 1.00. The substantial separation between regular and triggered responses confirms that HDW learns a watermark-specific spectral property rather than relying on the intrinsic effect of the trigger token. Importantly, both components of the spectral response remain observable after distillation. The DMD2 student retains a weak regular response of 0.041 and a stronger triggered response of 0.171, yielding a gap of 0.130 and a Z@50 of 5.90. Similarly, the PD student maintains regular and triggered responses of 0.035 and 0.158, respectively, with a gap of 0.123 and a Z@50 of 5.44. Although the spectral responses are attenuated relative to the teacher, both students remain clearly distinguishable from the benign reference, achieving AUC values of 0.95 and 0.94 and T@1\%F values of 0.90 and 0.88, respectively. These results directly support the two-level design of HDW. The weak regular response is inherited from the teacher to the distilled students, allowing the watermark property to remain involved in the generation behavior learned during distillation. The private trigger further strengthens the same spectral property, providing a more separable signal for ownership verification.

\begin{table}[t]
\centering
\caption{Spectral responses under regular and secret-triggered prompts
before and after diffusion distillation.}
\label{tab:spectral_response}
\scriptsize
\setlength{\tabcolsep}{3.2pt}
\resizebox{\columnwidth}{!}{
\begin{tabular}{l c c c c c c}
\toprule
Model
& $\Delta E_{\mathrm{reg}}$
& $\Delta E_{\mathrm{tr}}$
& Gap
& Z@50
& AUC
& T@1\%F \\
\midrule
Base Model
& 0.002 & 0.004 & 0.002
& 0.31 & 0.52 & 0.02 \\

Watermarked Teacher
& 0.051 & 0.254 & 0.203
& 8.84 & 1.00 & 1.00 \\

DMD2 Student
& 0.041 & 0.171 & 0.130
& 5.90 & 0.95 & 0.90 \\

PD Student
& 0.035 & 0.158 & 0.123
& 5.44 & 0.94 & 0.88 \\
\bottomrule
\end{tabular}
}
\end{table}

\textbf{Specificity of Secret-Trigger Amplification.} 
To examine whether the amplified spectral response is specific to the learned secret trigger, we construct two control trigger types. For the random-trigger control, we randomly sample 20 prefixes with the same length as the secret trigger and report the averaged results. For the shuffled-trigger control, we randomly shuffle the original secret trigger 10 times and report the averaged results. All trigger types are evaluated using the same prompt set and verification protocol. As shown in Table~\ref{tab:random_trigger_control}, only the correct secret trigger produces a pronounced amplification of the hereditary spectral response. For the watermarked teacher, the regular spectral response is $\Delta E_{\mathrm{reg}}=0.051$, while the secret trigger increases it to $\Delta E_{\mathrm{tr}}=0.254$, yielding a spectral gap of 0.203 and a Z@50 score of 8.84. This results in an AUC and T@1\%F of 1.00. In contrast, random and shuffled triggers produce $\Delta E_{\mathrm{tr}}$ values of only 0.055 and 0.052, which remain close to the regular response. Their corresponding gaps are only 0.004 and 0.001, with AUC scores of 0.52 and 0.53 and T@1\%F values of 0.02. The trigger specificity is retained after distillation. For the DMD2 student, the correct secret trigger increases the spectral response from 0.041 to 0.171, producing a gap of 0.130 and a Z@50 score of 5.90. In comparison, random and shuffled triggers yield responses of only 0.044 and 0.043, with gaps of 0.003 and 0.002. Similarly, for the PD student, the secret trigger produces a response of 0.158 relative to a regular response of 0.035, resulting in a gap of 0.123 and a Z@50 score of 5.44, whereas random and shuffled triggers remain close to the regular spectral baseline. Their AUC values remain around 0.5 and their T@1\%F values remain near zero. These results confirm that the stronger spectral response is selectively associated with the learned secret trigger rather than being caused by the presence of arbitrary or unusual prompt prefixes. The trigger specificity is also preserved after both DMD2 and PD, supporting the use of secret-trigger amplification for private ownership verification.

\begin{table}[t]
\centering
\caption{Secret-trigger specificity against random and shuffled triggers.}
\label{tab:random_trigger_control}
\scriptsize
\setlength{\tabcolsep}{3.0pt}
\resizebox{\columnwidth}{!}{
\begin{tabular}{l l c c c c c c}
\toprule
Model
& Trigger Type
& $\Delta E_{\mathrm{reg}}$
& $\Delta E_{\mathrm{tr}}$
& Gap
& Z@50
& AUC
& T@1\%F\\
\midrule

\multirow{3}{*}{Teacher}
& Secret
& 0.051 & \textbf{0.254} & \textbf{0.203}
& \textbf{8.84} & \textbf{1.00} & \textbf{1.00} \\
& Random
& 0.051 & 0.055 & 0.004
& 1.77 & 0.52 & 0.02 \\
& Shuffled
& 0.051 & 0.052 & 0.001
& 1.70 & 0.53 & 0.02 \\

\midrule

\multirow{3}{*}{DMD2 Student}
& Secret
& 0.041 & \textbf{0.171} & \textbf{0.130}
& \textbf{5.90} & \textbf{0.95} & \textbf{0.90} \\
& Random
& 0.041 & 0.044 & 0.003
& 1.41 & 0.53 & 0.03 \\
& Shuffled
& 0.041 & 0.043 & 0.002
& 1.34 & 0.51 & 0.01 \\

\midrule

\multirow{3}{*}{PD Student}
& Secret
& 0.035 & \textbf{0.158} & \textbf{0.123}
& \textbf{5.44} & \textbf{0.94} & \textbf{0.88} \\
& Random
& 0.035 & 0.038 & 0.003
& 1.20 & 0.52 & 0.03 \\
& Shuffled
& 0.035 & 0.036 & 0.001
& 1.13 & 0.51 & 0.01 \\

\bottomrule
\end{tabular}
}
\end{table}

\subsection{Ablation Studies}

\textbf{Effect of Key Components.} We conduct ablation studies to examine the contributions of three key components in HDW: the weak regular-prompt bias, secret-trigger amplification, and the response-gap constraint. The weak regular-prompt bias allows the watermark property to participate in the generation behavior exposed during distillation. Secret-trigger amplification strengthens the inherited property for private verification, while the response-gap constraint explicitly separates the regular and triggered spectral responses. The results are reported in Table~\ref{tab:ablation_components_full}. 

The full HDW achieves the strongest verification performance under both distillation strategies. It produces a spectral gap of 0.130 on the DMD2 student and achieves an AUC of 0.95 and a T@1\%F of 0.90. Under PD, it maintains an AUC of 0.94 and a T@1\%F of 0.88. These results demonstrate that the three components jointly provide reliable watermark inheritance and low-false-positive ownership verification. Removing the weak regular-prompt bias substantially weakens watermark inheritance. The response gap decreases from 0.130 to 0.026, while the AUC and T@1\%F drop to 0.62 and 0.11 under DMD2 and to 0.58 and 0.07 under PD. Although the remaining trigger-specific objectives preserve limited discriminability, the sharp reduction in T@1\%F indicates that the response is not sufficiently stable for stringent verification. This result confirms that exposing a weak watermark property during regular generation is important for preserving ownership information through distillation. Removing secret-trigger amplification also leads to a clear performance degradation. Although the weak regular bias remains available for inheritance, the spectral gap decreases to 0.029. The resulting AUC values are 0.72 and 0.67 under DMD2 and PD, with corresponding T@1\%F values of only 0.21 and 0.15. This indicates that the weak regular response alone does not provide sufficient separation for private verification. Secret-trigger amplification is therefore needed to transform the inherited spectral property into a more distinguishable verification response. The response-gap constraint is particularly important under the low-false-positive setting. Without the gap loss, the model retains moderate AUC values of 0.82 under DMD2 and 0.78 under PD, but its spectral gap decreases to 0.052. The corresponding T@1\%F values also drop to 0.58 and 0.47, respectively. These results show that learning regular and triggered spectral responses without explicitly separating them provides only limited verification reliability. 

We further evaluate two degenerate variants. The Trigger-only variant removes both the weak regular bias and the response-gap constraint, leaving only trigger-specific supervision. Its performance approaches random discrimination after distillation, with AUC values of 0.55 and 0.52 and T@1\%F values of 0 under DMD2 and PD, respectively. The Weak-bias only variant similarly achieves AUC values of only 0.57 and 0.54, with T@1\%F values of 0.02 and 0.01. These results confirm the complementary roles of the two response levels: the weak regular bias supports watermark inheritance, whereas secret-trigger amplification and response separation enable reliable private verification.

\begin{table*}[t]
\centering
\caption{Ablation study on the key components of HDW.
Spectral Gap denotes the difference between the secret-triggered and
regular spectral responses of the DMD2 student.}
\label{tab:ablation_components_full}
\small
\setlength{\tabcolsep}{5.2pt}
\begin{tabular}{l c c c c cc cc}
\toprule
\multirow{2}{*}{Variant}
& \multicolumn{3}{c}{Components}
& \multirow{2}{*}{Gap}
& \multicolumn{2}{c}{DMD2}
& \multicolumn{2}{c}{PD} \\
\cmidrule(lr){2-4}
\cmidrule(lr){6-7}
\cmidrule(lr){8-9}
& Weak Bias
& Trigger Amp.
& Gap Loss
&
& AUC
& T@1\%F
& AUC
& T@1\%F\\
\midrule

\textbf{Full HDW}
& \cmark & \cmark & \cmark
& \textbf{0.130}
& \textbf{0.95} & \textbf{0.90}
& \textbf{0.94} & \textbf{0.88} \\

w/o Weak Bias
& \xmark & \cmark & \cmark
& 0.026
& 0.62 & 0.11
& 0.58 & 0.07 \\

w/o Trigger Amp.
& \cmark & \xmark & \cmark
& 0.029
& 0.72 & 0.21
& 0.67 & 0.15 \\

w/o Gap Loss
& \cmark & \cmark & \xmark
& 0.052
& 0.82 & 0.58
& 0.78 & 0.47 \\

Trigger-only
& \xmark & \cmark & \xmark
& 0.016
& 0.55 & 0.00
& 0.52 & 0.00 \\

Weak-bias only
& \cmark & \xmark & \xmark
& 0.007
& 0.57 & 0.02
& 0.54 & 0.01 \\

\bottomrule
\end{tabular}
\end{table*}

\begin{figure}[t]
\centering
\includegraphics[width=\columnwidth]{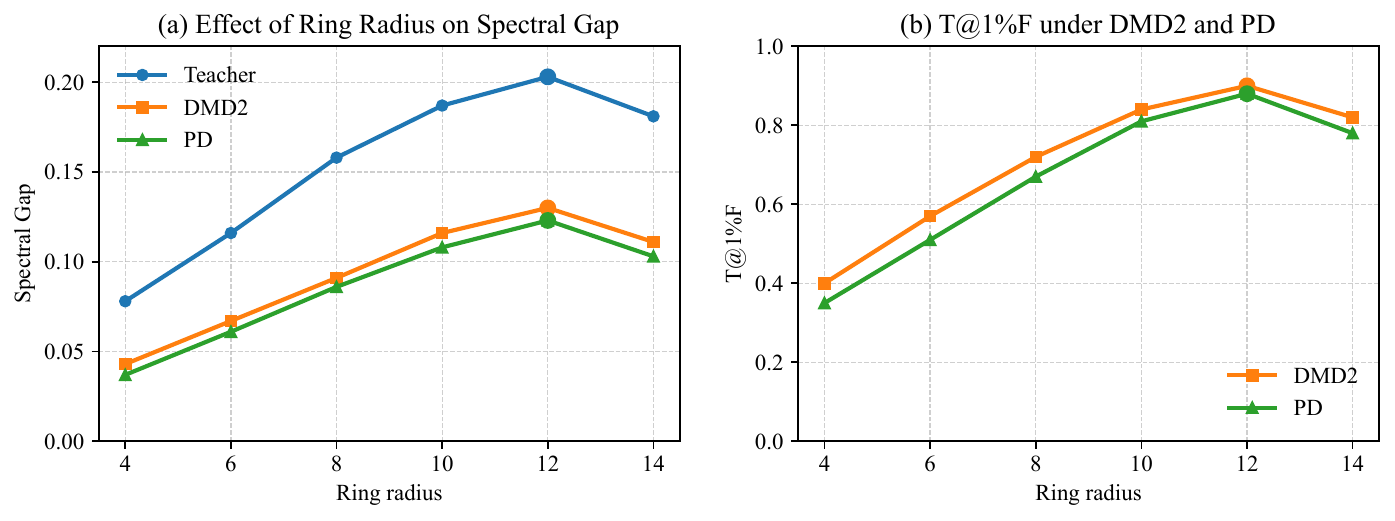}
\caption{Impact of ring radius on watermark robustness.
(a) Spectral gap under different ring radius for the teacher, DMD2
student, and PD student.
(b) T@1\%F under different ring radius for DMD2 and PD.}
\label{fig:ring_radius}
\end{figure}

\textbf{Effect of Ring Radius.} We further analyze the influence of the frequency-domain ring radius on watermark robustness. As shown in Fig.~\ref{fig:ring_radius}(a), the spectral gap increases steadily as the ring radius grows from 4 to 12. This trend is consistent across the watermarked teacher and the distilled students. Specifically, the teacher's spectral gap increases from 0.078 at $r=4$ to 0.203 at $r=12$, while the DMD2 and PD students increase from 0.043 and 0.037 to 0.130 and 0.123, respectively. When the radius is further enlarged to $r=14$, the spectral gap decreases for all three models, indicating weaker separation between regular and secret-triggered spectral responses. The verification performance under DMD2 and PD follows a similar trend. As shown in Fig.~\ref{fig:ring_radius}(b), T@1\%F improves consistently as the radius increases from 4 to 12. Under DMD2, T@1\%F increases from 0.40 to 0.90, while under PD it increases from 0.35 to 0.88. When the radius is further increased to $r=14$, the corresponding values decrease to 0.82 and 0.78. These results indicate that an intermediate ring radius provides the most favorable setting for post-distillation verification.

%% file: 6_conclusion.tex
\section{Conclusion}
In this work, we studied model watermarking for T2I diffusion models under diffusion distillation. We showed that watermark inheritance is closely related to whether the watermark property is consistently expressed in the teacher's regular generation behavior. Based on this observation, we proposed Hereditary Distributional Watermarking (HDW), which introduces a weak frequency-domain statistical bias under regular prompts and amplifies the same property under a private trigger for ownership verification. To address the attenuation of inherited responses after distillation, HDW further aggregates spectral evidence across multiple generations through batch-wise statistical testing. Experiments under DMD2 and Progressive Distillation demonstrate that HDW achieves AUCs of 0.95 and 0.94, respectively, while maintaining competitive generation quality and robustness to common post-processing distortions. These results demonstrate the effectiveness of encoding ownership information as a persistent distributional property for reliable watermark inheritance and post-distillation ownership verification.